\documentclass[
  aps,
  prx,
  reprint,
  superscriptaddress,
  amsmath,
  amssymb,
  floatfix
]{revtex4-2}
\usepackage{graphicx}
\usepackage{bm}
\usepackage{siunitx}
\usepackage{dcolumn}          
\usepackage{braket}
\usepackage[caption=false]{subfig}
\usepackage{silence}
\usepackage{hyperref}         

\hypersetup{colorlinks=true,allcolors=blue}
\usepackage{comment}
\usepackage{xcolor}
\definecolor{orange}{RGB}{210,110,0}

\begin{document}

\title{Deploying Tensor Network classifiers on IBM quantum computers}

\author{Maximilian R.~Scharf}
\thanks{These authors contributed equally to this work.}
\affiliation{Tensor AI Solutions GmbH, 89284 Pfaffenhofen an der Roth, Germany}
\affiliation{Institute for Complex Quantum Systems, Ulm University, 89081 Ulm, Germany}
\affiliation{Dipartimento di Fisica e Astronomia G. Galilei, Università degli Studi di Padova, I-35131 Padova, Italy}

\author{Carlo Divari}
\thanks{These authors contributed equally to this work.}
\affiliation{Tensor AI Solutions GmbH, 89284 Pfaffenhofen an der Roth, Germany}

\author{Gino Bishop}
\thanks{These authors contributed equally to this work.}
\affiliation{Tensor AI Solutions GmbH, 89284 Pfaffenhofen an der Roth, Germany}

\author{Timo Felser}
\affiliation{Tensor AI Solutions GmbH, 89284 Pfaffenhofen an der Roth, Germany}

\author{Marco Trenti}
\email[Contact author: ]{marco.trenti@tensor-solutions.com}
\affiliation{Tensor AI Solutions GmbH, 89284 Pfaffenhofen an der Roth, Germany}

\date{\today}

\begin{abstract}
We deploy a predictor for the full 10-class MNIST handwritten digits dataset and the Fashion-MNIST dataset on the latest Nighthawk R2 $\texttt{ibm\_phoenix}$ chip, setting a new record on reported test accuracies from quantum inference. To that end, we develop Quantum Tree Tensor Networks (QTTN) for standard Quantum Machine Learning (QML) applications, leveraging their unique architecture to enable dynamical reuse of qubits. This allows for trading circuit width against depth and consequently addressing quantum problems that were previously beyond the reach of NISQ hardware capabilities. As circuits are trained classically, keeping the QTTN's bond dimension low confines the depth of the transpiled circuits to practical bounds, albeit at the cost of the models’ expressivity. Mapped to quantum hardware, we achieve test accuracies of 88.2\% and 75.9\%, for the MNIST and Fashion-MNIST dataset, respectively. To the best of our knowledge, these are the highest numbers reported to date achieved via quantum inference, indicating that QTTNs are a viable path for scaling QML beyond toy problems on current NISQ devices.
\end{abstract}

\maketitle

\section*{Introduction}

Quantum machine learning (QML) explores whether the exponentially growing Hilbert space of a quantum system can be exploited to build more expressive or resource-efficient learning models. Due to their hybrid quantum-classical nature and reliance on relatively shallow circuits, variational quantum algorithms are widely regarded as the primary candidates for the noisy intermediate-scale quantum (NISQ) era. However, a significant gap persists between theoretical promise and experimental realization. The majority of reported QML successes rely on noise-free or simulated-noise environments \cite{Lazzarin_2022, Liao2023}, while empirical demonstrations on actual NISQ hardware remain scarce and are largely confined to toy problems \cite{Grant2018}. This discrepancy is driven by the high cost of hardware access during training, the instability of gradient-based optimization in noisy regimes, and the prevalence of barren plateaus \cite{Wang2021}. Yet, as the scale and fidelity of quantum processors have improved significantly, there is an urgent need to demonstrate that QML can deliver meaningful performance on real-world tasks.

In this work, we bridge this gap by decoupling model training from hardware execution. By optimizing circuits classically and deploying them on real hardware for inference only, we circumvent the prohibitive costs and noise-sensitivity associated with on-chip training. We identify quantum tree tensor network (QTTN) circuits as an ideal architecture for this hybrid approach. Beyond their role in simulating quantum systems, tensor networks represent a powerful framework in classical machine learning as well \cite{willner2026stochasticoptimizationtreetensor, scharf2026quantuminspiredrobustscalablesar, felser2026introduction, Felser2021}. QTTNs exploit this same structure to enable efficient classical training at bounded bond dimension while retaining a circuit representation for execution on quantum hardware. Their hierarchical structure can alleviate barren plateaus \cite{Pesah2021, Cervero2023}, and numerical studies have found that classification performance can remain robust under decoherence \cite{Huggins2019, Grant2018, Liao2023}. While the MNIST dataset has been used in prior simulated classifiers \cite{Grant2018, Hur_2022} and limited hardware experiments \cite{Wang_2022, anagolum2024elivagar, kornjača2024largescalequantumreservoirlearning, Chen2025}, most hardware studies have been restricted to binary tasks \cite{Zhang2026, Pan2023, röseler2025efficientquantumconvolutionalneural} or reduced test sets \cite{Guang2026}. Here, we deploy classically trained QTTN classifiers on IBM's $\texttt{ibm\_phoenix}$ processor to evaluate all ten classes of the complete MNIST \cite{lecun1998mnist} and Fashion-MNIST \cite{xiao2017fashionmnistnovelimagedataset} test sets. Finally, by varying the extent of qubit reuse, we investigate how the trade-off between circuit width and depth affects classification accuracy on quantum hardware.

\section*{Tree Tensor Network Circuits}
\begin{figure}
    \centering
    \includegraphics[width=\linewidth]{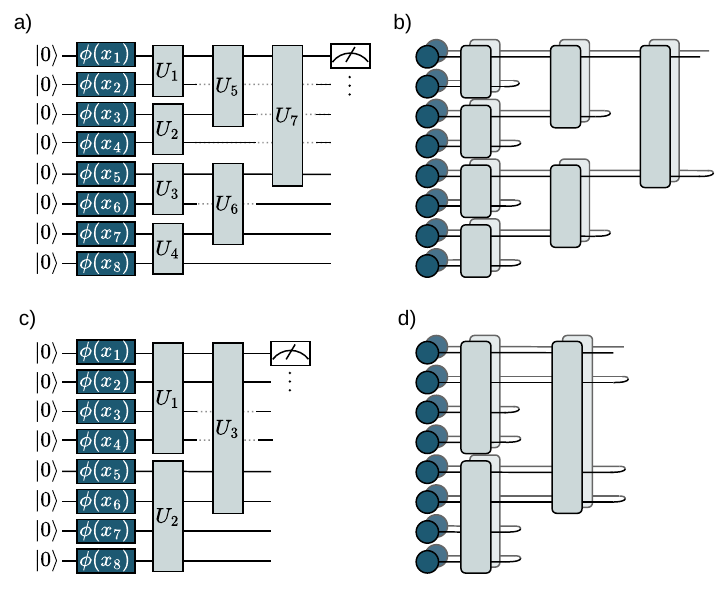}
    \caption{Examples of QTTN circuits and their equivalent TN representations. The circuits act on eight qubits, which are used to encode eight classical features $x_1,...,x_8$ through single-qubit rotations $\phi$. At the end of the circuit, one qubit is measured to compute the prediction of the model, e.g., for a binary classification task. Qubits that are not measured have to be traced out in the corresponding TN, while the indices that correspond to the measured qubit are left open to obtain the reduced density matrix. The examples include a QTTN where the gates are "connected" through one qubit (a) and its corresponding TN that has a bond dimension of $\chi=2$ (b) and a QTTN where gates are connected by two qubits (c), which corresponds to a bond dimension of $\chi=4$ in the TN (d).}
    \label{fig:QTTN}
\end{figure}

Tensor network quantum circuits are a family of variational quantum circuits whose gate structures are inspired by classical tensor network (TN) architectures. In particular, we will use quantum circuits that are based on tree tensor networks, which we will refer to as quantum tree tensor networks (QTTN). One of the main advantages of QTTNs is that they can be efficiently simulated classically, even for a large number of qubits way beyond what is possible with statevector simulation. This can be achieved by representing the circuit as an equivalent classical tensor network, whose contraction cost depends linearly on the number of qubits and polynomially on the \emph{bond dimension} $\chi$, a hyperparameter of the circuit that can be tuned to control expressivity (See Fig.~\ref{fig:QTTN}). Furthermore, QTTNs have been shown to avoid the barren plateau problem \cite{Cervero2023}, which may be related to their classical simulatability \cite{Cerezo2025}.

These two facts enable the classical optimization of large-scale QML models that achieve competitive performance on binary image classification tasks and are robust to noise and decoherence in simulations \cite{Huggins2019, Grant2018}. 

\begin{figure}
    \centering
    \includegraphics[width=\linewidth]{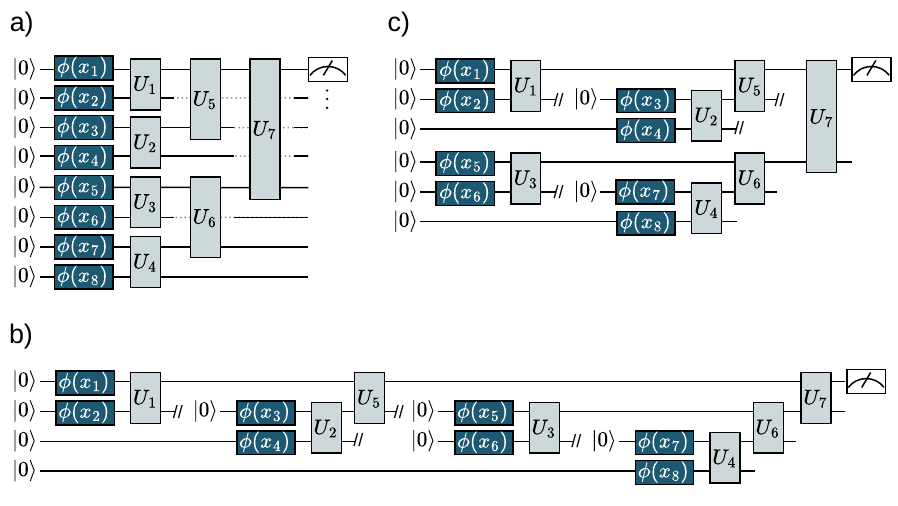}
    \caption{Illustration of the qubit-efficient reordering of QTTN circuits. a) A QTTN with $\chi=2$ acting on eight qubits in its original arrangement. b) The fully rearranged circuit where the qubits of all but the last layer are reused.  c) Partially reordered circuit where only those qubits that are traced out after the first layer are reused.}
    \label{fig:reordering}
\end{figure}

Finally, another distinctive feature of QTTNs is that their hierarchical structure allows certain qubits to be reset and reused during the execution, thereby reducing the number of physical qubits required to execute the circuit -- albeit at the cost of greater circuit depth. In Fig.~\ref{fig:reordering}, this is demonstrated using a simple example. For simplicity, we will only consider balanced trees here where the number of qubits they act on is a power of two. Then, the minimum number of physical qubits $Q$ that a QTTN with bond dimension $\chi$ acting on $N$ logical qubits requires is given by \cite{Huggins2019}
\begin{equation}
    Q=V\log_2\left(\frac{2N}{V}\right),
\end{equation}
where $V=\log_2{\chi}$ is the number of qubits that correspond to the virtual indices in the tensor network, i.~e., the number of qubits that connect two nodes in the QTTN. This lower bound is achieved by rearranging all layers of the tree in a qubit-efficient manner (Fig.~\ref{fig:reordering}b). However, one can choose to apply this principle only partially to some subtrees, while leaving the remaining ones as they are (Fig.~\ref{fig:reordering}c). This enables a more nuanced trade-off between physical qubits and circuit depth that can be tuned for the given hardware architecture. All of this is possible without any additional optimization steps regarding the circuit's parameters, as all reordered circuits are mathematically equivalent. Depending on how many layers of the tree are rearranged, starting from the bottom, we refer to this as the \emph{level} of qubit efficiency $(\mathcal{D})$. Note, that rearranging the circuit is only accessible if the hardware supports mid-circuit qubit resets.

\section*{Methods}
In this section we apply the previously presented framework to two standard machine learning datasets: the MNIST handwritten digit dataset and the Fashion MNIST dataset \cite{xiao2017fashionmnistnovelimagedataset}. Both datasets contain 60,000 training and 10,000 test images, assigned to ten different classes. Both datasets consist of single-channel grayscale images with a resolution of $28 \times 28$ pixels. Naive angle embedding on the raw data requires 784 logical qubits, which is currently unfeasible even with qubit-efficient mappings of the circuit \footnote{Even though some qubit-efficient layouts could theoretically fit on current hardware, the depth would be too large even for a bond dimension of two.}. Rendering the predictor applicable to NISQ hardware necessitates classical preprocessing of the images to reduce the input dimension, since qubit-efficient reordering requires an embedding that maps to a product state. For QTTN circuits, it is favorable to set the number of qubits to a power of two to obtain a balanced tree graph.

For the following experiments, we chose to work with QTTN circuits that act on 128 qubits in their original \emph{level} $\mathcal{D}=0$. In order to render those circuits executable on the target $\texttt{ibm\_phoenix}$ device providing 120 qubits, we make use of dynamical qubit resets characteristic for $\mathcal{D}>0$. We achieve this in two steps. First, we make use of standard image down-scaling techniques, bringing down the resolution to {$12\times 12$} pixels. Then, the 16 pixels with the lowest standard deviation in the training set are discarded, after which the remaining 128 pixels are encoded in the corresponding qubits through
\begin{equation}
    \ket{\phi(x)}=\frac{1}{\sqrt{1 + x^2}}\begin{pmatrix}1\\ x\end{pmatrix}=R_y(2\arctan(x))\ket{0}\,,
\end{equation}
where $x$ is the grayscale value normalized to be in the range $[0,1]$ for each pixel, based on the values in the training set.

To further simplify the problems and reduce the depth of the circuits, we split the full multiclass classification problems into ten binary classification tasks each. For each class, we train a dedicated quantum circuit model that learns to recognize the corresponding class. For example, the circuit that corresponds to the class with index 0 is trained to predict the label "1" (or "true") if the input image has ground truth label zero and "0" (or "false") for all other classes. The full problem can be solved this way by combining (stacking) the confidences of all ten circuits for the positive prediction. In doing so, we trade circuit depth for the number of circuits to be executed. Given a chip hosting a sufficiently large number of qubits, those ten circuits can also be executed in parallel, echoing the trade-off between number of qubits and circuit depth.

\begin{figure}[ht]
    \centering
    \includegraphics[width=0.8\columnwidth]{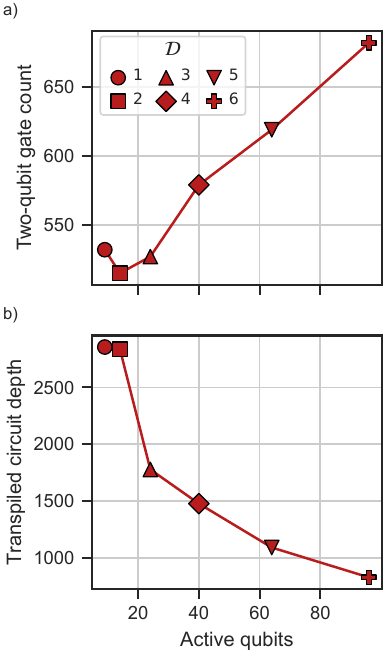}
    \caption{Circuit complexity for the deployed classifier with $\chi =2$ as a function of the number of active physical qubits. a) Total number of two-qubit gates in the transpiled circuit as a function of the number of active physical qubits. b) Corresponding circuit depth after transpilation. Data points represent the six investigated circuit configurations, labelled by their respective parameters $\mathcal{D}=1,\ldots,6$. Solid lines connect the configurations to guide the eye.}
    \label{fig:GatesDepth_vs_qubits}
\end{figure}

\begin{figure}[ht]
    \centering
    \includegraphics[width=0.96\columnwidth]{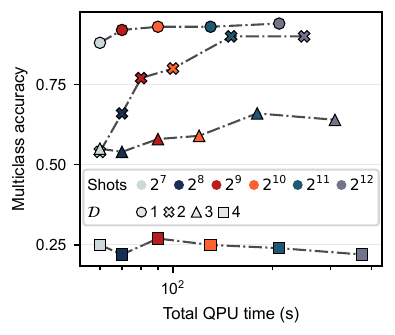}
    \caption{MNIST multiclass accuracy versus total QPU execution time. Marker shape indicates \emph{level} of qubit efficiency $\mathcal{D}$, and color indicates the number of measurement shots. Lines connect points at the same level. Results for $\mathcal{D}=5$ and $6$ are omitted for clarity because their accuracies are lower than those at $\mathcal{D}=4$, which are already below $50\%$. At $\mathcal{D}=1$, the points for $2^7$ and $2^8$ shots coincide in both execution time and accuracy.}
    \label{fig:Sample100}
\end{figure}

The spatial variability of gate fidelities and
readout errors across the \texttt{ibm\_phoenix} processor, brought our attention to optimize the mapping of logical qubits
onto physical qubits. To this end, we employed Mapomatic \cite{PRXQuantum.4.010327}, a calibration-aware mapping algorithm that
identifies connectivity-compatible subgraphs of the processor topology and ranks candidate layouts according to their estimated execution errors. Rather than independently optimizing the qubit placement for each binary classifier, which could introduce class-dependent variations in hardware noise, we adopted a common-layout
optimization strategy. Candidate mappings were generated from a reference circuit and subsequently evaluated
across all ten classifiers, allowing us to select a shared physical-qubit layout that minimized the estimated hardware error while maintaining compatibility with the different circuit structures.
\section*{Results}

\begin{figure}
\centering
\includegraphics[width=0.92\columnwidth]{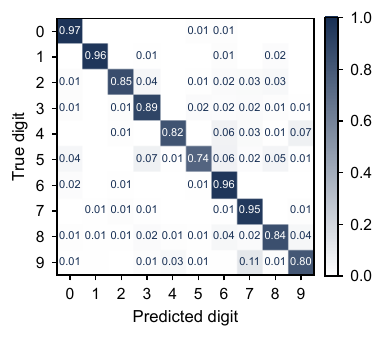}
    \caption{Normalized confusion matrix for ten-class MNIST classification obtained from the one-vs-rest quantum classifiers after linear multiclass calibration.}
    \label{fig:ConfusionMatrix}
\end{figure}

\begin{figure}
\centering
\includegraphics[width=0.92\columnwidth]{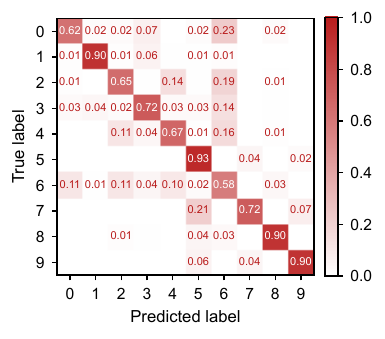}
    \caption{Normalized confusion matrix for ten-class Fashion-MNIST classification obtained from the one-vs-rest quantum classifiers without linear calibration.}
    \label{fig:ConfusionMatrixFashion}
\end{figure}

\begin{table*}[t]
  \caption{Per-class F1 scores for MNIST and Fashion-MNIST.
  Simulation and results on the \texttt{ibm\_phoenix} are shown for
  each class. Both the simulation and the quantum hardware results were obtained at \emph{level}
  $\mathcal{D}=1$. Digits and garments are paired by class index.}
  \label{tab:F1summary}
  \begin{ruledtabular}
  \renewcommand{\arraystretch}{1.12}
  \begin{tabular}{
      c
      *{2}{S[table-format=1.3]}
      @{\hspace{2em}}
      l
      *{2}{S[table-format=1.3]}
  }
    \multicolumn{3}{c}{\textbf{MNIST}} &
    \multicolumn{3}{c}{\textbf{Fashion-MNIST}} \\
    Digit & {Simulation} & {\texttt{ibm\_phoenix}} & Garment & {Simulation} & {\texttt{ibm\_phoenix}} \\
    \hline
    0 & 0.965 & 0.935 & T-shirt/top & 0.762 & 0.703 \\
    1 & 0.966 & 0.969 & Trouser     & 0.932 & 0.915 \\
    2 & 0.914 & 0.894 & Pullover    & 0.700 & 0.668 \\
    3 & 0.904 & 0.874 & Dress       & 0.793 & 0.746 \\
    4 & 0.902 & 0.874 & Coat        & 0.706 & 0.687 \\
    5 & 0.874 & 0.821 & Sandal      & 0.876 & 0.803 \\
    6 & 0.941 & 0.875 & Shirt       & 0.472 & 0.495 \\
    7 & 0.913 & 0.873 & Sneaker     & 0.867 & 0.793 \\
    8 & 0.885 & 0.849 & Bag         & 0.924 & 0.910 \\
    9 & 0.866 & 0.831 & Ankle boot  & 0.902 & 0.899 \\
  \end{tabular}
  \end{ruledtabular}
\end{table*}

\subsection{Classical training and simulations}

The classical training algorithm leverages the circuit's tensor network structure that enables an efficient noiseless simulation for bounded bond dimensions, independently of the number of qubits. The gates of the QTTN are parametrized as dense $n-$qubit unitaries with $n=2\log_2\chi$ that are only decomposed into native gates after training, e.~g., at deployment on real hardware. In principle, one could set each QTTN node to a fixed parameterized ansatz consisting of a combination of native gates. However, we found that this approach severely limits the models' expressivity and negatively affects the performance. Instead, we chose to work with QTTN models with low bond dimensions in order to reduce the depth of the transpiled circuits. That way, we predict the true class more faithfully than by utilizing a higher bond dimension combined with a hardware efficient gate ansatz.

We use the same circuit architecture for both datasets and all class-specific classifiers. Particularly, a QTTN of bond dimension two (one outgoing qubit) for all gates except the second-to-last layer of gates that has a bond dimension of four, i.~e., two qubits each that continue to the last gate (see Fig.~\ref{fig:circuit-diagrams} in the appendix). While dense unitaries lead to a costly decomposition of the last (four-qubit) gate in terms of added depth, it significantly improves the model’s accuracy in validation sets for both problems compared to a two-qubit gate. The last gate connects the two parts of the input that were previously processed separately, and rotates the measurement qubit into the desired state, making it the most important operation.

With this setup, combining the predictions of the ten class-specific circuits, we reach a test accuracy of 91.4\% on the MNIST handwritten digits dataset and 79.7\% on the Fashion-MNIST dataset in the classical noiseless simulation. While clearly lagging behind the current state of the art of classical machine learning methods, our goal is to raise the bar on the quality of results on quantum hardware that is accessible today. By increasing the bond dimension and thereby the model's expressivity, one can further improve the performances in noiseless simulations. For instance, with a bond dimension $\chi=8$ we achieved a test accuracy of 97.1\% and 85.5\% in classical simulations (MNIST and Fashion-MNIST, respectively). Albeit much closer to the classical state-of-the-art, these circuits are still out of reach for current quantum hardware.

\subsection{Classification performance on quantum hardware}
The original circuit architecture chosen, for $\mathcal{D}=0$ requires 128 logical qubits, exceeding the 120 programmable qubits available on the selected device and thus preventing its direct execution.
We then compiled six executable reorderings $\mathcal{D}=1,\ldots,6$, for each trained classifier by resetting and reusing qubits, allowing successive subtrees to occupy the same physical register. The six reorderings therefore implement the same ideal classifier while differing in the number of active qubits and in transpiled depth (Fig.~\ref{fig:GatesDepth_vs_qubits}).\\
To select the \emph{level} of qubit efficiency and measurement budget (the number of shots), we randomly sampled 10 images from each of the 10 classes in the MNIST test set. The outputs of the ten binary classifiers using this balanced set of 100 images, were combined to reconstruct the multiclass predictions, whose accuracy was evaluated as a function of the total QPU execution time. As shown in Fig.~\ref{fig:Sample100}, the configuration corresponding to level $\mathcal{D}=1$ and $2^{10}$ shots provided the most favorable compromise between predictive accuracy and computational cost among the configurations investigated. This configuration was therefore selected for the subsequent large-scale hardware experiments.
Using the physical layout illustrated in Appendix Fig.~\ref{fig:Phoenix-Chosen-Layout}, we evaluated the classification architecture on the complete MNIST test set, comprising 10,000 images. To compensate for systematic differences in the confidence scores produced by the ten independently implemented binary classifiers, we introduced an additional trainable linear calibration layer acting on their outputs. This layer learns a linear transformation of the individual classification scores, improving their relative calibration before combining them into the final multiclass predictions. The calibration parameters were optimized using a subset of the training set with 1,000 samples, ensuring that the test set remains independent of the calibration procedure. The resulting multiclass classification accuracy reached $88.2\%$, corresponding to an improvement of 0.6 percentage points over the uncalibrated predictions. The corresponding confusion matrix is presented in Fig.~\ref{fig:ConfusionMatrix}.

To further investigate the generalization of the proposed architecture to a different image-classification task, we extended the hardware evaluation to the complete Fashion-MNIST test set, comprising 10,000 images distributed across ten clothing categories. The experiments followed the same deployment and optimization strategy, retaining the selected \emph{level} $\mathcal{D}$, measurement budget, and physical-qubit layout. In contrast to MNIST, the application of the trainable calibration layer did not yield a significant improvement in classification performance. We therefore report the results obtained directly from the uncalibrated quantum confidence scores, which achieved an overall multiclass accuracy of $75.9\%$ and a confusion matrix shown in Fig.~\ref{fig:ConfusionMatrixFashion}. The class-wise F1 scores for both dataset are summarized in Table~\ref{tab:F1summary}, providing a more detailed assessment of the classification
performance across the corresponding classes.
\section*{Discussion and outlook}
\setcounter{subsection}{0}
Qubit reuse enabled ten-class inference on the complete MNIST and Fashion-MNIST test sets with a QTTN whose original 128-qubit circuit exceeded the capabilities of the 120-qubit processing unit. The MNIST sweep favored the shallowest executable reordering. Further reuse saved physical qubits, but the resulting increase in transpiled depth was accompanied by lower classification accuracy.

\subsection{Benchmarking Against Prior Work}
 Previous experimental benchmarks using MNIST and Fashion-MNIST have typically been constrained by reduced dataset sizes, limited class subsets or suboptimal classification accuracies. In contrast, our QTTN achieves $87.6\%$ accuracy on the complete MNIST test set (increasing to $88.2\%$ following score calibration) and $75.9\%$ on the complete Fashion-MNIST test set. These results represent a significant improvement over the surveyed literature; for instance, prior reports on MNIST range from  $17\%$ to $86.7\%$ ~\cite{anagolum2024elivagar, Wang_2022, kornjača2024largescalequantumreservoirlearning, Chen2025}, while benchmarks for Fashion-MNIST have remained considerably lower \cite{Wang_2022}.
It is worth noting that higher accuracies have been achieved via photonic Gaussian boson sampling ~\cite{9mb1-t3w4}. However, this approach employs quantum-generated features followed by classical classification rather than direct gate-based quantum inference. In our implementation, the trained quantum circuits produced the class scores directly.
 \subsection{Hardware scalability and outlook}
In noiseless simulations, increasing the bond dimension to $\chi=8$ improved classification accuracy to $97.1\%$ on MNIST and $85.5\%$ on Fashion-MNIST. At $\mathcal{D}=1$, increasing $\chi$ from 4 to 8 raised the number of active qubits from 96 to 112, the transpiled circuit depth from approximately $5\times10^3$ to $5.8\times10^4$, and the CZ gate count from approximately $10^4$ to nearly $10^5$. Although both configurations remained within the processor's qubit capacity for both datasets, the order-of-magnitude increase in circuit depth and CZ gate count makes the larger circuits more susceptible to noise, potentially offsetting the accuracy gains observed in noiseless simulations.

Other methods posing as promising alternatives to the adopted product state embedding can be investigated further. Disentanglers from the multiscale entanglement renormalization ansatz (MERA) or quantum convolution and pooling layers \cite{Cong2019} could couple neighbouring branches before coarse-graining. Comparing these architectures at matched two-qubit gate counts can be used to test whether such interactions improve classification within the same gate budget.

Finally, we used neither error suppression nor error mitigation during the hardware experiments. We argue that the readout qubit is a particularly promising target for dynamical decoupling. Each binary classifier derives its score from this qubit, yet the compiled schedule leaves it idle for extended intervals before measurement. Carefully calibrated decoupling pulses during these intervals could neutralize dephasing and therefore preserve the class signal more reliably.

\begin{acknowledgments}
The work of all authors was supported by Tensor AI Solutions GmbH. We acknowledge the use of IBM Quantum Credits via the IBM Quantum Startups Program for this work. The views expressed are those of the authors and do not reflect the official policy or position of IBM or the IBM Quantum Platform team.
\end{acknowledgments}

\section*{Data availability}
The data supporting this study, in particular the trained circuits, are openly available at the github page \href{https://github.com/Tensor-AI-Solutions/DeployingTensorNetworksClassifiersOnIBMQuantumComputers}{DeployingTensorNetworksClassifiersOnIBMQuantumComputers}.

\section*{Author contributions}
M.S., C.D.~and G.B.~contributed in equal parts to this work. M.S.~performed the classical simulations and training, G.B.~and C.D.~the deployment on quantum hardware. The manuscript was written by these three authors. T.F.~and M.T.~coordinated and revised the work and provided technical background.

\section*{Use of AI tools}
The plotting script for the connectivity map in the appendix was developed with the help of GPT-6.2 Astra. Apart from that, no AI tools were used. The authors remain fully responsible for the content, analyses and conclusions presented in this work.

\bibliography{refs}

@article{Huggins2019,
   title={Towards quantum machine learning with tensor networks},
   volume={4},
   ISSN={2058-9565},
   url={http://dx.doi.org/10.1088/2058-9565/aaea94},
   DOI={10.1088/2058-9565/aaea94},
   number={2},
   journal={Quantum Science and Technology},
   publisher={IOP Publishing},
   author={Huggins, William and Patil, Piyush and Mitchell, Bradley and Whaley, K Birgitta and Stoudenmire, E Miles},
   year={2019},
   month=Jan, pages={024001} }

@article{Wang2021,
   title={Noise-induced barren plateaus in variational quantum algorithms},
   volume={12},
   ISSN={2041-1723},
   url={http://dx.doi.org/10.1038/s41467-021-27045-6},
   DOI={10.1038/s41467-021-27045-6},
   number={1},
   journal={Nature Communications},
   publisher={Springer Science and Business Media LLC},
   author={Wang, Samson and Fontana, Enrico and Cerezo, M. and Sharma, Kunal and Sone, Akira and Cincio, Lukasz and Coles, Patrick J.},
   year={2021},
   month=Nov }

@article{Liao2023,
   title={Decohering tensor network quantum machine learning models},
   volume={5},
   ISSN={2524-4914},
   url={http://dx.doi.org/10.1007/s42484-022-00095-9},
   DOI={10.1007/s42484-022-00095-9},
   number={1},
   journal={Quantum Machine Intelligence},
   publisher={Springer Science and Business Media LLC},
   author={Liao, Haoran and Convy, Ian and Yang, Zhibo and Whaley, K. Birgitta},
   year={2023},
   month=Jan }

@article{Cervero2023,
   title={Barren plateaus in quantum tensor network optimization},
   volume={7},
   ISSN={2521-327X},
   url={http://dx.doi.org/10.22331/q-2023-04-13-974},
   DOI={10.22331/q-2023-04-13-974},
   journal={Quantum},
   publisher={Verein zur Forderung des Open Access Publizierens in den Quantenwissenschaften},
   author={Cervero Martín, Enrique and Plekhanov, Kirill and Lubasch, Michael},
   year={2023},
   month=Apr, pages={974} }

@article{Pesah2021,
   title={Absence of Barren Plateaus in Quantum Convolutional Neural Networks},
   volume={11},
   ISSN={2160-3308},
   url={http://dx.doi.org/10.1103/PhysRevX.11.041011},
   DOI={10.1103/physrevx.11.041011},
   number={4},
   journal={Physical Review X},
   publisher={American Physical Society (APS)},
   author={Pesah, Arthur and Cerezo, M. and Wang, Samson and Volkoff, Tyler and Sornborger, Andrew T. and Coles, Patrick J.},
   year={2021},
   month=Oct }

@article{Cerezo2025,
   title={Does provable absence of barren plateaus imply classical simulability?},
   volume={16},
   ISSN={2041-1723},
   url={http://dx.doi.org/10.1038/s41467-025-63099-6},
   DOI={10.1038/s41467-025-63099-6},
   number={1},
   journal={Nature Communications},
   publisher={Springer Science and Business Media LLC},
   author={Cerezo, M. and Larocca, Martin and García-Martín, Diego and Diaz, N. L. and Braccia, Paolo and Fontana, Enrico and Rudolph, Manuel S. and Bermejo, Pablo and Ijaz, Aroosa and Thanasilp, Supanut and Anschuetz, Eric R. and Holmes, Zoë},
   year={2025},
   month=Aug }

@article{9mb1-t3w4,
  title = {Enhancing Image Recognition Using Gaussian Boson Sampling},
  author = {Gong, Si-Qiu and Chen, Ming-Cheng and Liu, Hua-Liang and Su, Hao and Gu, Yi-Chao and Tang, Hao-Yang and Jia, Meng-Hao and Deng, Yu-Hao and Sun, Han-Tao and Wei, Qian and Wang, Hui and Zhong, Han-Sen and Jiang, Xiao and Li, Li and Liu, Nai-Le and Deng, Dong-Ling and Lu, Chao-Yang and Pan, Jian-Wei},
  journal = {Phys. Rev. Lett.},
  volume = {137},
  issue = {8},
  pages = {080603},
  numpages = {8},
  year = {2026},
  month = {Aug},
  publisher = {American Physical Society},
  doi = {10.1103/9mb1-t3w4},
  url = {https://link.aps.org/doi/10.1103/9mb1-t3w4}
}

@misc{Guang2026,
      title={Distilling Datasets into Shallow Circuits for Quantum Machine Learning}, 
      author={Guang Lin and Qibin Zhao},
      year={2026},
      eprint={2609.28229},
      archivePrefix={arXiv},
      primaryClass={quant-ph},
      url={https://arxiv.org/abs/2609.28229},
      }

@article{Zhang2026,
author={Zhang, Chuanyu
and Lu, Zhide
and Zhao, Liangtian
and Xu, Shibo
and Li, Weikang
and Wang, Ke
and Chen, Jiachen
and Wu, Yaozu
and Jin, Feitong
and Zhu, Xuhao
and Gao, Yu
and Tan, Ziqi
and Cui, Zhengyi
and Zhang, Aosai
and Wang, Ning
and Zou, Yiren
and Li, Tingting
and Shen, Fanhao
and Zhong, Jiarun
and Bao, Zehang
and Zhu, Zitian
and Song, Zixuan
and Deng, Jinfeng
and Dong, Hang
and Zhang, Pengfei
and Jiang, Wenjie
and Sun, Zheng-Zhi
and Shen, Pei-Xin
and Li, Hekang
and Guo, Qiujiang
and Wang, Zhen
and Hao, Jie
and Wang, H.
and Deng, Dong-Ling
and Song, Chao},
title={Experimental demonstration of quantum continual learning with superconducting qubits},
journal={npj Quantum Information},
year={2026},
month={Jan},
day={06},
volume={12},
number={1},
pages={28},
issn={2056-6387},
doi={10.1038/s41534-025-01174-y},
url={https://doi.org/10.1038/s41534-025-01174-y}
}

@article{Chen2025,
author={Chen, Jiachen
and Wu, Yaozu
and Yang, Zhen
and Xu, Shibo
and Ye, Xuan
and Li, Daili
and Wang, Ke
and Zhang, Chuanyu
and Jin, Feitong
and Zhu, Xuhao
and Gao, Yu
and Tan, Ziqi
and Cui, Zhengyi
and Zhang, Aosai
and Wang, Ning
and Zou, Yiren
and Li, Tingting
and Shen, Fanhao
and Zhong, Jiarun
and Bao, Zehang
and Zhu, Zitian
and Song, Zixuan
and Deng, Jinfeng
and Dong, Hang
and Zhang, Pengfei
and Zhang, Wei
and Li, Hekang
and Guo, Qiujiang
and Wang, Zhen
and Li, Ying
and Wang, Xiaoting
and Song, Chao
and Wang, H.},
title={Quantum ensemble learning with a programmable superconducting processor},
journal={npj Quantum Information},
year={2025},
month={May},
day={21},
volume={11},
number={1},
pages={83},
issn={2056-6387},
doi={10.1038/s41534-025-01037-6},
url={https://doi.org/10.1038/s41534-025-01037-6}
}

@misc{röseler2025efficientquantumconvolutionalneural,
      title={Efficient Quantum Convolutional Neural Networks for Image Classification: Overcoming Hardware Constraints}, 
      author={Peter Röseler and Oliver Schaudt and Helmut Berg and Christian Bauckhage and Matthias Koch},
      year={2025},
      eprint={2505.05957},
      archivePrefix={arXiv},
      primaryClass={quant-ph},
      url={https://arxiv.org/abs/2505.05957}, 
}

@inproceedings{anagolum2024elivagar,
  author    = {Anagolum, Sashwat and Alavisamani, Narges and Das, Poulami and Qureshi, Moin and Kessler, Eugene and Shi, Yufei},
  title     = {{\'{E}}liv{\'{a}}gar: Efficient Quantum Circuit Search for Classification},
  booktitle = {Proceedings of the 29th ACM International Conference on Architectural Support for Programming Languages and Operating Systems, Volume 2},
  series    = {ASPLOS '24},
  year      = {2024},
  pages     = {336--353},
  numpages  = {18},
  location  = {La Jolla, CA, USA},
  publisher = {Association for Computing Machinery},
  address   = {New York, NY, USA},
  doi       = {10.1145/3620665.3640354},
  url       = {https://doi.org/10.1145/3620665.3640354}
}

@misc{kornjača2024largescalequantumreservoirlearning,
      title={Large-scale quantum reservoir learning with an analog quantum computer}, 
      author={Milan Kornjača and Hong-Ye Hu and Chen Zhao and Jonathan Wurtz and Phillip Weinberg and Majd Hamdan and Andrii Zhdanov and Sergio H. Cantu and Hengyun Zhou and Rodrigo Araiza Bravo and Kevin Bagnall and James I. Basham and Joseph Campo and Adam Choukri and Robert DeAngelo and Paige Frederick and David Haines and Julian Hammett and Ning Hsu and Ming-Guang Hu and Florian Huber and Paul Niklas Jepsen and Ningyuan Jia and Thomas Karolyshyn and Minho Kwon and John Long and Jonathan Lopatin and Alexander Lukin and Tommaso Macrì and Ognjen Marković and Luis A. Martínez-Martínez and Xianmei Meng and Evgeny Ostroumov and David Paquette and John Robinson and Pedro Sales Rodriguez and Anshuman Singh and Nandan Sinha and Henry Thoreen and Noel Wan and Daniel Waxman-Lenz and Tak Wong and Kai-Hsin Wu and Pedro L. S. Lopes and Yuval Boger and Nathan Gemelke and Takuya Kitagawa and Alexander Keesling and Xun Gao and Alexei Bylinskii and Susanne F. Yelin and Fangli Liu and Sheng-Tao Wang},
      year={2024},
      eprint={2407.02553},
      archivePrefix={arXiv},
      primaryClass={quant-ph},
      url={https://arxiv.org/abs/2407.02553}, 
}

@article{Pan2023,
author={Pan, Xiaoxuan
and Cao, Xi
and Wang, Weiting
and Hua, Ziyue
and Cai, Weizhou
and Li, Xuegang
and Wang, Haiyan
and Hu, Jiaqi
and Song, Yipu
and Deng, Dong-Ling
and Zou, Chang-Ling
and Wu, Re-Bing
and Sun, Luyan},
title={Experimental quantum end-to-end learning on a superconducting processor},
journal={npj Quantum Information},
year={2023},
month={Mar},
day={01},
volume={9},
number={1},
pages={18},
issn={2056-6387},
doi={10.1038/s41534-023-00685-w},
url={https://doi.org/10.1038/s41534-023-00685-w}
}

@inproceedings{Wang_2022,
   series={DAC ’22},
   title={QuantumNAT: quantum noise-aware training with noise injection, quantization and normalization},
   url={http://dx.doi.org/10.1145/3489517.3530400},
   DOI={10.1145/3489517.3530400},
   booktitle={Proceedings of the 59th ACM/IEEE Design Automation Conference},
   publisher={ACM},
   author={Wang, Hanrui and Gu, Jiaqi and Ding, Yongshan and Li, Zirui and Chong, Frederic T. and Pan, David Z. and Han, Song},
   year={2022},
   month={July}, 
   pages={1–6},
   collection={DAC ’22} 
}

@article{Grant2018,
   title={Hierarchical quantum classifiers},
   volume={4},
   ISSN={2056-6387},
   url={http://dx.doi.org/10.1038/s41534-018-0116-9},
   DOI={10.1038/s41534-018-0116-9},
   number={1},
   journal={npj Quantum Information},
   publisher={Springer Science and Business Media LLC},
   author={Grant, Edward and Benedetti, Marcello and Cao, Shuxiang and Hallam, Andrew and Lockhart, Joshua and Stojevic, Vid and Green, Andrew G. and Severini, Simone},
   year={2018},
   month=Dec }

@article{Lazzarin_2022,
   title={Multi-class quantum classifiers with tensor network circuits for quantum phase recognition},
   volume={434},
   ISSN={0375-9601},
   url={http://dx.doi.org/10.1016/j.physleta.2022.128056},
   DOI={10.1016/j.physleta.2022.128056},
   journal={Physics Letters A},
   publisher={Elsevier BV},
   author={Lazzarin, Marco and Galli, Davide Emilio and Prati, Enrico},
   year={2022},
   month=May, pages={128056} }

@article{Hur_2022,
   title={Quantum convolutional neural network for classical data classification},
   volume={4},
   ISSN={2524-4914},
   url={http://dx.doi.org/10.1007/s42484-021-00061-x},
   DOI={10.1007/s42484-021-00061-x},
   number={1},
   journal={Quantum Machine Intelligence},
   publisher={Springer Science and Business Media LLC},
   author={Hur, Tak and Kim, Leeseok and Park, Daniel K.},
   year={2022},
   month=Feb }

@article{PRXQuantum.4.010327,
  title = {Suppressing Quantum Circuit Errors Due to System Variability},
  author = {Nation, Paul D. and Treinish, Matthew},
  journal = {PRX Quantum},
  volume = {4},
  issue = {1},
  pages = {010327},
  numpages = {9},
  year = {2023},
  month = {Mar},
  publisher = {American Physical Society},
  doi = {10.1103/PRXQuantum.4.010327},
  url = {https://link.aps.org/doi/10.1103/PRXQuantum.4.010327}
}

@book{felser2026introduction,
  editor    = {Felser, Timo and Montangero, Simone},
  title     = {Introduction to Tensor Network Methods: From Many-Body Quantum Systems to Machine Learning},
  edition   = {2},
  year      = {2026},
  publisher = {Springer},
  address   = {Cham},
  series    = {Graduate Texts in Physics},
  isbn      = {978-3-032-17634-9},
  doi       = {10.1007/978-3-032-17635-6}
}

@article{Felser2021,
    author  = {Felser, Timo and Trenti, Marco and Sestini, Lorenzo
               and Gianelle, Alessio and Zuliani, Davide
               and Lucchesi, Donatella and Montangero, Simone},
    title   = {Quantum-inspired machine learning on high-energy physics data},
    journal = {npj Quantum Information},
    year    = {2021},
    volume  = {7},
    number  = {1},
    pages   = {111},
    doi     = {10.1038/s41534-021-00443-w},
    url     = {https://doi.org/10.1038/s41534-021-00443-w},
    issn    = {2056-6387}
}

@misc{willner2026stochasticoptimizationtreetensor,
      title={Stochastic Optimization of Tree Tensor Networks}, 
      author={Marius Willner and Maximilian Scharf and André Uschmajew and Timo Felser and Marco Trenti},
      year={2026},
      eprint={2609.00870},
      archivePrefix={arXiv},
      primaryClass={math.OC},
      url={https://arxiv.org/abs/2609.00870}, 
}

@misc{scharf2026quantuminspiredrobustscalablesar,
      title={Quantum-Inspired Robust and Scalable SAR Object Classification}, 
      author={Maximilian Scharf and Marco Trenti and Felix Bock and Padraig Davidson and Tobias Brosch and Benjamin Rodrigues de Miranda and Sigurd Huber and Timo Felser},
      year={2026},
      eprint={2604.25755},
      archivePrefix={arXiv},
      primaryClass={quant-ph},
      url={https://arxiv.org/abs/2604.25755}, 
}

@article{Cong2019,
author={Cong, Iris
and Choi, Soonwon
and Lukin, Mikhail D.},
title={Quantum convolutional neural networks},
journal={Nature Physics},
year={2019},
month={Dec},
day={01},
volume={15},
number={12},
pages={1273-1278},
issn={1745-2481},
doi={10.1038/s41567-019-0648-8},
url={https://doi.org/10.1038/s41567-019-0648-8}
}

@misc{xiao2017fashionmnistnovelimagedataset,
      title={Fashion-MNIST: a Novel Image Dataset for Benchmarking Machine Learning Algorithms}, 
      author={Han Xiao and Kashif Rasul and Roland Vollgraf},
      year={2017},
      eprint={1708.07747},
      archivePrefix={arXiv},
      primaryClass={cs.LG},
      url={https://arxiv.org/abs/1708.07747}, 
}

@misc{lecun1998mnist,
  title = {The MNIST Database of Handwritten Digits},
  author = {LeCun, Yann and Cortes, Corinna and Burges, Christopher J. C.},
  year = {1998},
  url = {http://yann.lecun.com/exdb/mnist/}
}

\onecolumngrid
\vspace{1.5\baselineskip}
\twocolumngrid

\setcounter{equation}{0}
\renewcommand{\theequation}{A\arabic{equation}}
\setcounter{figure}{0}
\renewcommand{\thefigure}{A\arabic{figure}}
\section*{End Matter}
\subsection*{Appendix A: Physical-qubit layout and circuit compilation}

\begin{figure*}[htbp]
    \centering
    \includegraphics[width=\columnwidth
     ]{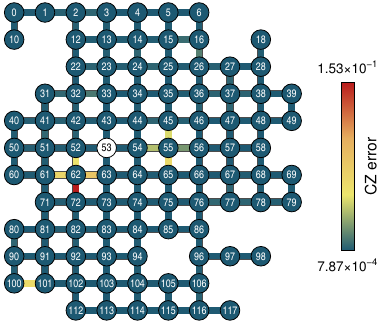}
    \caption{Connectivity map of the 96 active physical qubits of $\texttt{ibm\_phoenix}$ employed in the hardware benchmarks. The layout reproduces the grid-like coupling architecture of the processor, displaying only the drafted qubits and their corresponding connections. The color of each connection encodes the associated CZ gate error rate. Active qubits are shown in blue, while the measured qubit is in white.}
    \label{fig:Phoenix-Chosen-Layout}
\end{figure*}

\begin{figure*}[htbp]
    \centering

    \begin{minipage}[t]{0.4\textwidth}
        \centering
        \includegraphics[width=\linewidth]
        {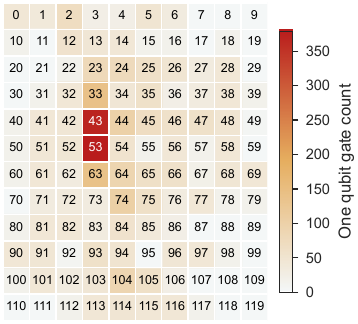}
    \end{minipage}
    \hfill
    \begin{minipage}[t]{0.4\textwidth}
        \centering
        \includegraphics[width=\linewidth]
        {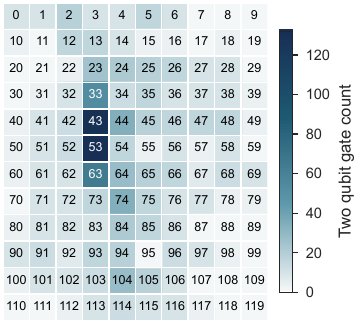}
        
    \end{minipage}

   \caption{
        Distribution of native quantum gates across the physical
        qubits of $\texttt{ibm\_phoenix}$ for the transpiled circuit
        configuration with $\mathcal{D}=1$.
        The left and right panels show the distributions of
        single-qubit and two-qubit gates, respectively.
        Each cell represents a physical qubit, with its index
        indicated numerically and its color encoding the
        corresponding gate count. The measurement qubit (index 53) is has the highest gate count
        in each panel, followed by its nearest neighbour qubit (index 43).
    }
    \label{fig:D1-Gate-Distribution}
\end{figure*}

\begin{figure*}
    \centering
    \includegraphics[height=0.96\textheight]{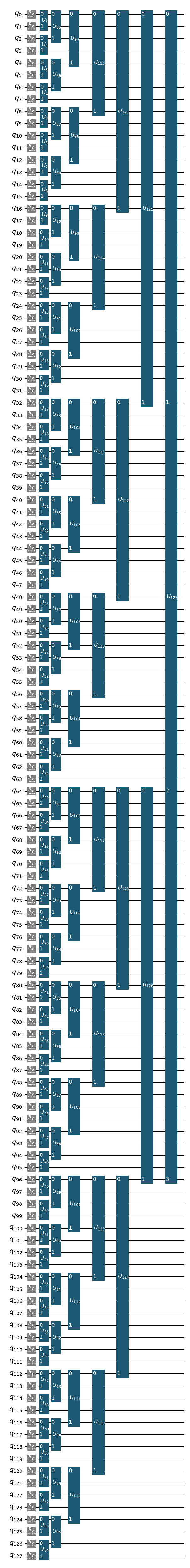}    
    \hspace{10pt}
    \includegraphics[height=0.96\textheight]{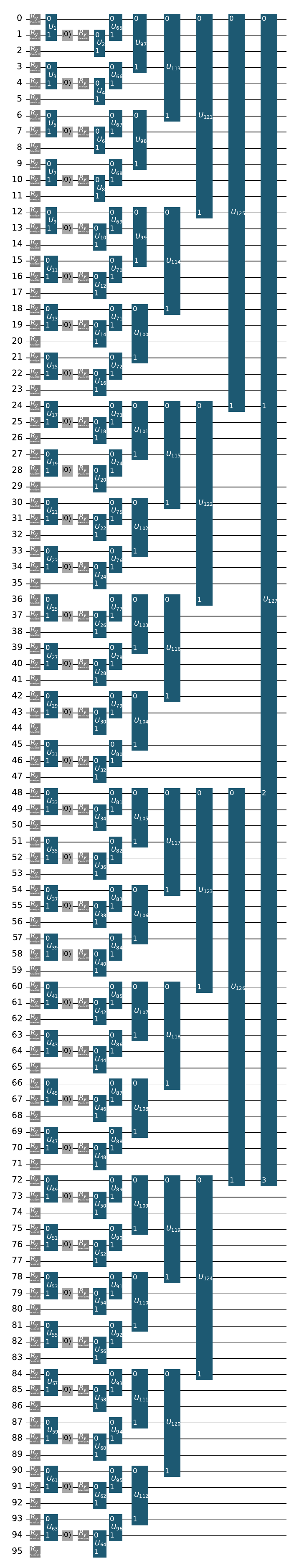}    
    \hspace{10pt}
    \includegraphics[height=0.96\textheight]{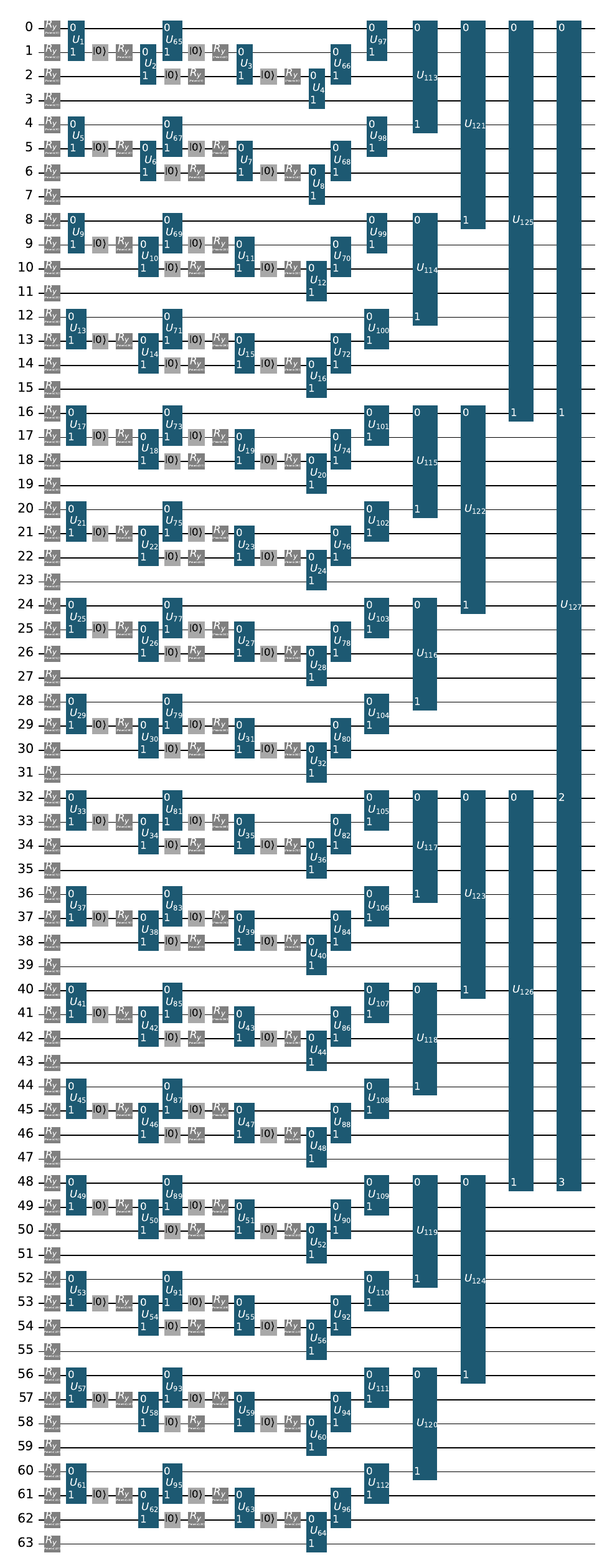}    
    \caption{Circuit diagrams before transpilation of the QTTNs with level $\mathcal{D}=0,1,2$ from left to right, respectively. Note that all QTTN gates (blue) act on two qubits, except for the last one acting on four qubits.}
    \label{fig:circuit-diagrams}
\end{figure*}

Figure ~\ref{fig:circuit-diagrams} shows the QTTN circuits before transpilation for $\mathcal{D}=0,1,2$, illustrating how successive \emph{levels} of qubit efficiency change the circuit width and depth. For the $\mathcal{D}=1$ configuration used in the full-test-set runs, Fig.~\ref{fig:Phoenix-Chosen-Layout} shows the selected 96-qubit layout ported onto $\texttt{ibm\_phoenix}$. Post transpilation, the distribution of single and two-qubit gates across all physical qubits is shown in Fig.~\ref{fig:D1-Gate-Distribution}. As can be verified from Fig.~\ref{fig:Phoenix-Chosen-Layout}, the final readout qubit (index 53) and one of its nearest neighbors (index 43) in the processor's coupling topology expose the highest two-qubit gate counts. 

\begin{table*}[t]
  \caption{Calibration parameters of the physical qubits used in the fixed layout.}
  \label{tab:summary}
  \begin{ruledtabular}
  \renewcommand{\arraystretch}{1}
  \begin{tabular}{
      S[table-format=3.0]
      S[table-format=3.3]
      S[table-format=3.3]
      S[table-format=1.2e-2]
      S[table-format=1.2e-2]
      @{\hspace{4mm}}
      S[table-format=3.0]
      S[table-format=3.3]
      S[table-format=3.3]
      S[table-format=1.2e-2]
      S[table-format=1.2e-2]
  }
  {Qubit} & {$T_1\,[\mu\mathrm{s}]$} & {$T_2\,[\mu\mathrm{s}]$} & {1Q Error} & {Readout Error} & {Qubit} & {$T_1\,[\mu\mathrm{s}]$} & {$T_2\,[\mu\mathrm{s}]$} & {1Q Error} & {Readout Error} \\
  {}&{}&{}&{$\{R_x,R_z,X\}$}&{}&{}&{}&{}&{$\{R_x,R_z,X\}$}&{}\\[2pt]
    \hline
    \noalign{\vskip 2pt}
0 & 203.030 & 120.591 & 2.51e-04 & 5.37e-03 & 58 & 60.514 & 104.601 & 1.20e-04 & 1.49e-02 \\
  1 & 149.448 & 176.113 & 1.88e-04 & 6.84e-03 & 60 & 228.641 & 142.224 & 2.78e-04 & 9.28e-03 \\
  2 & 168.479 & 102.007 & 7.29e-04 & 8.79e-03 & 61 & 156.546 & 219.908 & 1.53e-04 & 3.17e-03 \\
  3 & 164.882 & 158.717 & 2.09e-04 & 3.17e-03 & 62 & 166.062 & 87.259 & 1.23e-02 & 4.86e-02 \\
  4 & 258.340 & 120.846 & 1.70e-04 & 5.62e-03 & 63 & 181.669 & 248.349 & 2.22e-04 & 5.62e-03 \\
  5 & 131.934 & 132.955 & 1.58e-04 & 3.42e-03 & 64 & 162.024 & 95.173 & 1.82e-04 & 1.27e-02 \\
  6 & 167.807 & 114.260 & 2.02e-04 & 4.15e-03 & 65 & 120.621 & 162.624 & 2.58e-04 & 8.79e-03 \\
  10 & 99.177 & 132.220 & 2.60e-04 & 3.10e-02 & 66 & 128.835 & 128.452 & 1.68e-04 & 1.03e-02 \\
  12 & 76.994 & 83.248 & 4.97e-04 & 4.64e-03 & 67 & 162.751 & 180.391 & 1.76e-04 & 4.39e-03 \\
  13 & 170.703 & 104.438 & 3.54e-04 & 1.27e-02 & 68 & 181.392 & 211.528 & 1.67e-04 & 4.39e-03 \\
  14 & 181.236 & 117.301 & 2.30e-04 & 4.64e-03 & 69 & 139.072 & 211.079 & 2.54e-04 & 5.62e-03 \\
  15 & 184.522 & 135.416 & 4.34e-04 & 5.62e-03 & 71 & 224.265 & 144.402 & 6.28e-04 & 1.29e-02 \\
  16 & 172.369 & 158.574 & 1.77e-04 & 7.08e-03 & 72 & 161.792 & 198.907 & 3.27e-04 & 4.15e-03 \\
  18 & 78.587 & 92.477 & 3.91e-04 & 9.28e-03 & 73 & 206.891 & 102.537 & 1.96e-04 & 2.69e-02 \\
  22 & 30.787 & 46.393 & 1.61e-04 & 4.08e-02 & 74 & 124.625 & 171.272 & 2.00e-04 & 3.66e-03 \\
  23 & 62.056 & 96.006 & 3.19e-04 & 7.57e-03 & 75 & 201.722 & 118.529 & 2.27e-04 & 7.08e-03 \\
  24 & 140.468 & 144.211 & 8.82e-04 & 2.22e-02 & 76 & 184.218 & 196.003 & 2.53e-04 & 4.39e-03 \\
  25 & 154.116 & 153.236 & 2.81e-04 & 3.66e-03 & 77 & 110.372 & 11.458 & 2.53e-03 & 2.61e-02 \\
  26 & 170.804 & 151.027 & 1.49e-04 & 6.84e-03 & 78 & 186.603 & 236.714 & 1.28e-04 & 2.93e-03 \\
  27 & 206.682 & 195.959 & 3.17e-04 & 6.35e-03 & 79 & 95.048 & 101.200 & 2.68e-04 & 5.13e-03 \\
  28 & 142.982 & 144.479 & 2.45e-04 & 5.13e-03 & 80 & 272.638 & 234.257 & 1.30e-04 & 7.32e-03 \\
  31 & 194.595 & 154.557 & 3.40e-04 & 1.51e-02 & 81 & 189.295 & 190.708 & 2.55e-04 & 9.52e-03 \\
  32 & 175.637 & 222.090 & 1.86e-04 & 5.86e-03 & 82 & 185.181 & 115.533 & 3.41e-04 & 5.13e-03 \\
  33 & 310.415 & 113.327 & 1.30e-04 & 2.93e-03 & 83 & 191.539 & 215.729 & 1.81e-04 & 3.66e-03 \\
  34 & 106.345 & 138.754 & 2.76e-04 & 4.15e-03 & 84 & 253.533 & 131.560 & 1.54e-04 & 6.35e-03 \\
  35 & 243.501 & 201.185 & 2.57e-04 & 9.03e-03 & 85 & 163.253 & 198.882 & 1.39e-04 & 3.17e-03 \\
  36 & 166.436 & 191.681 & 1.73e-04 & 5.13e-03 & 86 & 212.310 & 159.719 & 2.01e-04 & 3.17e-03 \\
  37 & 23.944 & 42.097 & 7.21e-04 & 2.27e-02 & 90 & 163.077 & 153.090 & 3.58e-04 & 4.64e-03 \\
  38 & 241.438 & 271.719 & 2.94e-04 & 3.66e-03 & 91 & 122.394 & 111.831 & 1.18e-04 & 6.35e-03 \\
  39 & 212.892 & 177.046 & 2.79e-04 & 8.79e-03 & 92 & 130.866 & 147.551 & 1.74e-04 & 3.91e-03 \\
  40 & 189.842 & 155.509 & 4.59e-04 & 1.15e-02 & 93 & 197.223 & 147.209 & 2.16e-04 & 6.59e-03 \\
  41 & 32.601 & 56.228 & 5.52e-04 & 1.59e-02 & 94 & 127.660 & 173.457 & 2.46e-04 & 3.42e-03 \\
  42 & 161.297 & 122.654 & 7.63e-04 & 2.83e-02 & 96 & 173.061 & 199.699 & 1.98e-04 & 6.59e-03 \\
  43 & 180.634 & 189.427 & 1.94e-04 & 3.42e-03 & 97 & 209.041 & 128.641 & 1.59e-04 & 4.39e-03 \\
  44 & 199.356 & 118.825 & 3.61e-04 & 1.15e-02 & 98 & 175.753 & 172.261 & 2.81e-04 & 4.15e-03 \\
  45 & 167.957 & 204.375 & 4.09e-04 & 2.17e-02 & 100 & 136.961 & 163.043 & 1.68e-04 & 1.78e-02 \\
  46 & 215.035 & 166.311 & 1.59e-04 & 3.66e-03 & 101 & 195.352 & 236.310 & 2.59e-04 & 2.69e-03 \\
  47 & 135.995 & 203.252 & 1.31e-04 & 7.32e-03 & 102 & 204.340 & 112.172 & 4.01e-04 & 6.59e-03 \\
  48 & 281.061 & 264.494 & 1.52e-04 & 6.35e-03 & 103 & 159.422 & 199.361 & 1.45e-04 & 3.42e-03 \\
  49 & 239.022 & 292.709 & 2.15e-04 & 6.35e-03 & 104 & 187.940 & 148.774 & 1.86e-04 & 3.91e-03 \\
  50 & 217.344 & 235.159 & 1.83e-04 & 3.17e-03 & 105 & 103.618 & 138.056 & 1.48e-04 & 2.93e-03 \\
  51 & 39.901 & 71.547 & 5.79e-04 & 1.12e-02 & 106 & 225.084 & 117.854 & 1.87e-04 & 4.15e-03 \\
  52 & 105.978 & 140.135 & 1.67e-04 & 6.35e-03 & 112 & 157.626 & 203.092 & 2.13e-04 & 5.86e-03 \\
  53 & 79.994 & 100.249 & 3.03e-04 & 1.42e-02 & 113 & 208.333 & 140.402 & 2.02e-04 & 2.93e-03 \\
  54 & 190.279 & 171.276 & 2.63e-04 & 2.93e-03 & 114 & 135.480 & 196.378 & 1.82e-04 & 3.17e-03 \\
  55 & 143.684 & 149.255 & 2.09e-03 & 5.83e-02 & 115 & 248.406 & 193.289 & 2.63e-04 & 5.37e-03 \\
  56 & 184.944 & 200.668 & 3.01e-04 & 4.39e-03 & 116 & 191.256 & 244.257 & 1.59e-04 & 3.42e-03 \\
  57 & 255.034 & 181.632 & 1.47e-04 & 6.59e-03 & 117 & 219.999 & 166.364 & 2.82e-04 & 3.66e-03 \\
  \end{tabular}
  \end{ruledtabular}
\end{table*}

\end{document}